\ifdefined\kanjiskip\PassOptionsToPackage{dvipdfmx}{graphicx}\fi

\documentclass[aps,prl,twocolumn,nolongbibliography]{revtex4-2}
\usepackage{amsmath,amssymb,bm,braket,graphicx,color}
\newcommand{\cor}[1]{\langle\!\langle #1\rangle\!\rangle}

\begin{document}

\title{Thermodynamic indicators of electronic chirality and gyrotropy}

\author{Hiroaki Kusunose$^1$ and Yuki Yanagi$^2$}
\affiliation{
$^1$Department of Physics, Meiji University, Kawasaki 214-8571, Japan \\
$^2$Liberal Arts and Sciences, Toyama Prefectural University, Imizu 939-0398, Japan
}

%\date{\today}

\begin{abstract}
We derive thermodynamic indicators of electronic chirality and gyrotropy from the static electromagnetic kernel.
At third order in the wave vector, it yields a gauge-invariant, time-reversal-even axial tensor whose pseudoscalar and traceless parts are the indicators of chirality and gyrotropy, conjugate to the current helicity, i.e., the static correlation between the magnetization current and the magnetic field.
We give Bloch-state expressions suitable for first-principles calculations, clarify the molecular limit, and demonstrate the indicators in a tight-binding model.
\end{abstract}

\maketitle

\textit{Introduction}.---Chirality is a ubiquitous concept spanning diverse hierarchical scales in nature~\cite{Barron2004,Wagniere2007,Bousquet2025}.
It emerges in systems where both mirror and spatial inversion symmetries are broken, and provides a platform for various cross-correlated phenomena~\cite{Rikken2001,Yoda2015,Tokura2018,Atzori2021}, such as the Edelstein effect~\cite{Edelstein1990,Furukawa2017} and chirality-induced spin selectivity~\cite{Gohler2011,Naaman2020,Inui2020,Evers2022,Bloom2024}.
Its scope has expanded beyond static structures to emergent chirality in helical magnetic orders~\cite{Dzyaloshinskii1965,Togawa2012,Togawa2016}, electronic orbital orders~\cite{Shimizu2020,Hayami2023,Ishitobi2026}, and elementary excitations carrying angular momentum~\cite{Zhang2014,Ishito2023,Ueda2023,Juraschek2025,Zhang2026}.

Chirality, originally defined by Lord Kelvin through the mirror-image relationship~\cite{Kelvin1904}, was redefined by Barron as a time-reversal-even (TR-even) pseudoscalar with emphasis on its TR nature~\cite{Barron1986,Barron2012,Kishine2022,Kusunose2024}.
In crystals and molecules, it has been embodied quantitatively by a symmetry-adapted multipole basis~\cite{Dubovik1975,Dubovik1990,Hayami2018,Kusunose2020,Hayami2024a} as the electric toroidal monopole and quadrupoles belonging to the identity representation of the point group~\cite{Kusunose2024,Oiwa2022,Kishine2022,Hoshino2023,Inda2024,Muller2026}.
Despite significant interest in the quantum-mechanical aspects of chirality~\cite{GomezOrtiz2024,Hayami2024b,Winkler2026,Kuniyoshi2026}, its behavior as a thermodynamic order parameter and its coupling to a conjugate field remain unclear.
The natural optical activity, commonly used to characterize chirality, is a dynamical response to an external light field, whose magnitude and sign depend on the frequency.
A thermodynamic indicator that characterizes the equilibrium state itself, without reference to any external field, is required~\cite{Spaldin2026}, as a gauge-invariant complement to the component representation in terms of a complete multipole basis.

In this Letter, we derive such indicators of electronic chirality and gyrotropy from the $q^3$ term of the static electromagnetic kernel, in a modern gauge-invariant fashion~\cite{Resta1994,Xiao2005,Thonhauser2005,Xiao2010,Vanderbilt2018} suitable for evaluation based on density functional theory.
They are conjugate to the current helicity, i.e., the static correlation between the magnetization current and the associated magnetic field, which requires no TR symmetry breaking.
We present their helicity and Bloch representations and the molecular limit, and demonstrate them for a tight-binding model with a chirality-inducing field, covering both insulating and metallic states.

\textit{Static electromagnetic kernel}.---We consider electrons in a crystal described by the Kohn--Sham Hamiltonian $H$ including the periodic potential $U(\bm{r})$ and the spin-orbit coupling (SOC), and use Gaussian units throughout.
The velocity operator is $\bm{v}=(i/\hbar)[H,\bm{r}]=\bm{p}/m_0+\lambda\bm{\sigma}\times\bm{\nabla}U$ with $\lambda=\hbar/4m_0^2c^2$, where $m_0$ and $-e$ are the mass and charge of an electron.
Including the spin magnetization current, the Fourier component of the current density operator is $\bm{j}_{\bm{q}}=-e\sum_{ab}\braket{a|\bm{w}(\bm{q})|b}c_a^\dagger c_b^{}$ with the ``total velocity'' operator,
\begin{align}
\bm{w}(\bm{q})
=\frac{1}{2}\left\{\bm{v},e^{-i\bm{q}\cdot\bm{r}}\right\}
+i\kappa_s(\bm{q}\times\bm{\sigma})e^{-i\bm{q}\cdot\bm{r}},
\label{eq:w}
\end{align}
where $\kappa_s=g\hbar/4m_0$ ($g$ is the g-factor).
For a static vector potential $\bm{A}(\bm{r})$, the first-order change of the thermodynamic potential vanishes in equilibrium, and the second-order one is
\begin{align}
\Omega^{(2)}
=\frac{V}{2c^2}\sum_{\bm{q}}K_{\alpha\beta}(\bm{q})A^\alpha_{-\bm{q}}A^\beta_{\bm{q}},
\label{eq:Omega2}
\end{align}
where repeated Greek indices are summed over $x,y,z$.
The static electromagnetic kernel $K_{\alpha\beta}(\bm{q})=e^2[(n_e/m_0)\delta_{\alpha\beta}+P_{\alpha\beta}(\bm{q})]$ consists of the diamagnetic term ($n_e=N_e/V$ is the electron density) and the current-current correlation (the derivation is found in~\cite{Ma2015,SM}),
\begin{align}
&P_{\alpha\beta}(\bm{q})
=-\frac{1}{V}\sum_{\bm{k}}\sum_{nm}\Pi_{nm}
\braket{n_-|w^\alpha_{\bm{k}}(\bm{q})|m_+}
\notag\\&\hspace{5mm}\times
\braket{m_+|w^\beta_{\bm{k}}(-\bm{q})|n_-}.
\label{eq:P}
\end{align}
Here, $\ket{n_\pm}$ is the cell-periodic part of the Bloch state of band $n$ at the wave vector $\bm{k}_\pm=\bm{k}\pm\bm{q}/2$ with the energy $\epsilon_{n\pm}$, $\Pi_{nm}=-(f_{n-}-f_{m+})/(\epsilon_{n-}-\epsilon_{m+})$ with the Fermi distribution function $f_n=1/(e^{(\epsilon_n-\mu)/(k_{\rm B}T)}+1)$, and $\bm{w}_{\bm{k}}(\bm{q})=e^{-i\bm{k}_-\cdot\bm{r}}\bm{w}(\bm{q})e^{i\bm{k}_+\cdot\bm{r}}=\bm{v}_{\bm{k}}+i\kappa_s\bm{q}\times\bm{\sigma}$, where $\bm{v}_{\bm{k}}=\hbar^{-1}\partial H_{\bm{k}}/\partial\bm{k}$ and $H_{\bm{k}}$ is the Bloch Hamiltonian.

Gauge invariance requires the transversality, i.e., $q_\alpha K_{\alpha\beta}(\bm{q})=K_{\alpha\beta}(\bm{q})q_\beta=0$, to all orders in $\bm{q}$.
Together with $K_{\alpha\beta}(\bm{q})=K_{\beta\alpha}(-\bm{q})=K_{\alpha\beta}^*(-\bm{q})$, the kernel is restricted to the form~\cite{SM},
\begin{align}
&
K^{\rm odd}_{\alpha\beta}(\bm{q})
=2ic^2r_eG(\bm{q})\epsilon_{\alpha\beta\gamma}q_\gamma,
\label{eq:Kodd}
\\&
K^{\rm even}_{\alpha\beta}(\bm{q})
=-c^2\epsilon_{\alpha\mu\nu}\epsilon_{\beta\rho\lambda}q_\mu q_\rho \chi_{\nu\lambda}(\bm{q}),
\label{eq:Keven}
\end{align}
for the parts odd and even in $\bm{q}$, where $r_e=e^2/m_0c^2$ is the classical electron radius.
$G(\bm{q})$ is a real pseudoscalar function even in $\bm{q}$, and $\chi_{\nu\lambda}(\bm{q})$ is the nonlocal magnetic susceptibility.
Since $\Omega^{(2)}$ is quadratic in $\bm{A}$, the static kernel is even under time reversal, and its form is determined solely by the crystallographic point group.
Expanding as $G(\bm{q})=g_0+D_{\alpha\beta}q_\alpha q_\beta+\cdots$ and $\chi_{\alpha\beta}(\bm{q})=\chi_{\alpha\beta}+\cdots$, we obtain
\begin{align}
&\Omega^{(2)}
=-r_eg_0\int d\bm{r}\,\bm{A}\cdot\bm{B}
-\frac{1}{2}\chi_{\alpha\beta}\int d\bm{r}\,B_\alpha B_\beta
\notag\\&\hspace{5mm}
+r_eD_{\alpha\beta}\int d\bm{r}\,\epsilon_{\alpha\gamma\delta}B_\gamma\partial_\beta B_\delta+\cdots,
\label{eq:OmegaB}
\end{align}
with $\bm{B}=\bm{\nabla}\times\bm{A}$.
The Chern--Simons coefficient $g_0$ vanishes in equilibrium, as no macroscopic current flows in a uniform magnetic field~\cite{Ma2015,Zhong2016,Ocana2023}.
The $q^2$ term gives the uniform susceptibility $\chi_{\alpha\beta}$, known as the Fukuyama formula~\cite{Fukuyama1971,Ogata2015,Ozaki2021}.
The $q^3$ term, the lowest-order term that can distinguish handedness in equilibrium, is completely characterized by the symmetric, TR-even axial tensor $D_{\alpha\beta}$, which is dimensionless owing to the factor $r_e$.

\textit{Indicators and conjugate fields}.---We decompose $D_{\alpha\beta}=G_0\delta_{\alpha\beta}+G_{\alpha\beta}$ with $G_{\alpha\alpha}=0$.
For a field with a single wave vector, $\bm{A}={\rm Re}(\bm{a}e^{i\bm{q}\cdot\bm{r}})$ with $\bm{q}=q\hat{\bm{q}}$, we introduce the current-helicity density,
\begin{align}
Z_G\equiv\frac{1}{V}\int d\bm{r}\,\bm{B}\cdot(\bm{\nabla}\times\bm{B})
=\frac{i}{2}q^3\hat{\bm{q}}\cdot(\bm{a}\times\bm{a}^*).
\label{eq:ZG}
\end{align}
Then, the $q^3$ term of Eq.~\eqref{eq:OmegaB} becomes $\Omega_{\rm ETM}+\Omega_{\rm ETQ}$,
\begin{align}
&
\Omega_{\rm ETM}=-r_eV G_0 Z_G,
\label{eq:ETM}
\\&
\Omega_{\rm ETQ}=-r_eV G_{\alpha\beta} \left(\hat{q}_\alpha\hat{q}_\beta-\frac{\delta_{\alpha\beta}}{3}\right)Z_G.
\label{eq:ETQ}
\end{align}
The pseudoscalar $G_0$ has the symmetry of the electric toroidal monopole (ETM); it is the indicator of chirality~\cite{Barron1986,Hayami2018,Oiwa2022,Kishine2022,Kusunose2024} and is finite only in the 11 chiral point groups.
The traceless part $G_{\alpha\beta}$, of the electric-toroidal-quadrupole (ETQ) type with the components $G_u=(2G_{zz}-G_{xx}-G_{yy})/2\sqrt{3}$, $G_v=(G_{xx}-G_{yy})/2$, $G_{yz}$, $G_{xz}$, and $G_{xy}$, is the indicator of gyrotropy; it is finite also in the achiral point groups $m$, $mm2$, $\bar{4}$, and $\bar{4}2m$ (Table~\ref{tab:pg}).

\begin{table}[thb]
\caption{\label{tab:pg}
Components of $D_{\alpha\beta}$ allowed by symmetry ($\checkmark$) in the crystallographic point groups; all the components vanish in the other 17 point groups. The principal axis is along $z$; the twofold axis or the mirror normal is along $y$ for $2$ and $m$, a twofold axis is along $x$ for $222$, $422$, $32$, $622$, and $\bar{4}2m$, and the mirror normals are along $x$ and $y$ for $mm2$.
}
\begin{ruledtabular}
\begin{tabular}{lcccccc}
Point group & $G_0$ & $G_u$ & $G_v$ & $G_{yz}$ & $G_{xz}$ & $G_{xy}$ \\
\hline\hline
$1$ & $\checkmark$ & $\checkmark$ & $\checkmark$ & $\checkmark$ & $\checkmark$ & $\checkmark$ \\
$2$ & $\checkmark$ & $\checkmark$ & $\checkmark$ & & $\checkmark$ & \\
$222$ & $\checkmark$ & $\checkmark$ & $\checkmark$ & & & \\
$4$, $422$, $3$, $32$, $6$, $622$ & $\checkmark$ & $\checkmark$ & & & & \\
$23$, $432$ & $\checkmark$ & & & & & \\
\hline
$m$ & & & & $\checkmark$ & & $\checkmark$ \\
$mm2$ & & & & & & $\checkmark$ \\
$\bar{4}$ & & & $\checkmark$ & & & $\checkmark$ \\
$\bar{4}2m$ & & & $\checkmark$ & & & \\
\end{tabular}
\end{ruledtabular}
\end{table}

In equilibrium with no external field, no transport current flows, and the curl of the static field is given solely by the magnetization current, $\bm{\nabla}\times\bm{B}=(4\pi/c)\bm{j}_M$ with $\bm{j}_M=c(\bm{\nabla}\times\bm{M})$.
Thus $Z_G=(4\pi/cV)\int d\bm{r} \bm{B}\cdot\bm{j}_M$ is the static correlation between the magnetization current and the associated magnetic field.
It is a TR-even pseudoscalar that can be finite even with $\int d\bm{r}\bm{B}=0$, and requires no TR symmetry breaking.
It should be distinguished from the optical chirality (Lipkin's zilch) of propagating electromagnetic waves~\cite{Lipkin1964,Tang2010}, which is a dynamical quantity containing the electric field as well.

The $q^3$ term in Eq.~(\ref{eq:OmegaB}) also describes a magnetization induced by the spatial variation of the internal field in the presence of $D_{\alpha\beta}$,
\begin{align}
&
M^{\rm ind}_\alpha
=-\frac{\delta\Omega}{\delta B_\alpha}
=r_e\left(2G_0\delta_{\alpha\beta}-G_{\alpha\beta}\right)(\bm{\nabla}\times\bm{B})_\beta
\notag\\&\hspace{5mm}
+r_e\epsilon_{\alpha\beta\gamma}[G,S]_{\beta\gamma},
\label{eq:Mind}
\end{align}
where $S_{\alpha\beta}=(\partial_\alpha B_\beta+\partial_\beta B_\alpha)/2$ and $[G,S]$ denotes the matrix commutator.
The ETM part, $\bm{M}^{\rm ind}=(8\pi r_e/c)G_0\bm{j}_M$, is parallel to the magnetization current.
Although Eq.~\eqref{eq:Mind} has the same tensorial form as the current-induced magnetization (Edelstein effect), the two are distinct~\cite{Ma2015}: the latter is a nonequilibrium response to a transport current in the transport limit (i.e., adiabatic limit, first $\bm{q}\to0$, and then $\omega\to0$), arises from the Fermi surface, and vanishes in insulators~\cite{Edelstein1990,Ma2015,Zhong2016,Ocana2023}, whereas Eq.~\eqref{eq:Mind} is an equilibrium response in the static limit (first $\omega\to0$, and then $\bm{q}\to0$), contains interband contributions, and remains finite in insulators.
Their relation parallels that between the Drude weight and the orbital magnetic susceptibility~\cite{Resta2017}.
The term $-r_eVG_0Z_G$ gives a contribution analogous to the Lifshitz invariant of the Dzyaloshinskii--Moriya interaction~\cite{Bogdanov1989}.

\textit{Helicity representation}.---Let $\hat{\bm{e}}_\pm=(\hat{\bm{e}}_1\pm i\hat{\bm{e}}_2)/\sqrt{2}$ be the circular polarization vectors with $\hat{\bm{e}}_1\times\hat{\bm{e}}_2=\hat{\bm{q}}$, and $w^\pm=\hat{\bm{e}}_\pm\cdot\bm{w}_{\bm{k}}(\bm{q})=v^\pm\mp\kappa_sq\sigma^\pm$.
Contracting Eq.~\eqref{eq:Kodd} with $\epsilon_{\alpha\beta\gamma}\hat{q}_\gamma$, we obtain from Eq.~\eqref{eq:P},
\begin{align}
G(\bm{q})=-\frac{m_0}{4qV}\sum_{\bm{k}}\sum_{nm}\Pi_{nm}\sum_s^{\pm1}s\left|\braket{n_-|w^s|m_+}\right|^2.
\label{eq:helicity}
\end{align}
Namely, $G(\bm{q})$ is the difference of the static susceptibilities to the currents with the helicity $\pm$, and the chirality indicator is nothing but the susceptibility to the current helicity.
Equation~\eqref{eq:helicity} is manifestly gauge invariant, as the matrix elements appear only through their absolute squares.
This form is practically useful to obtain $D_{\alpha\beta}$ through numerical derivative for both continuum and tight-binding models, i.e., extracting the $q^2$ coefficient of Eq.~\eqref{eq:helicity} at sufficiently small $q$, since it requires neither $\bm{k}$ derivatives of the Bloch states nor more than a double band sum as compared with the Bloch representation below.
It also avoids the convergence problem of the multiple band sums with respect to the band truncation in the Bloch representation.

\textit{Bloch representation}.---We introduce the resolvent $\mathcal{G}\equiv(i\omega_p+\mu-H_{\bm{k}})^{-1}$ with the Matsubara frequency $\omega_p$; it is diagonal in the Bloch states at $\bm{k}$, and satisfies the exact operator identity $\partial_{k_a}\mathcal{G}=\hbar\mathcal{G}v^a_{\bm{k}}\mathcal{G}$.
Expanding Eq.~\eqref{eq:P} in $\bm{q}$ with this identity, every term takes the form of the band correlator of operators, $A_1,\cdots,A_N$,
\begin{align}
&\cor{A_1,\cdots,A_N}
\equiv
\frac{k_{\rm B}T}{V}\sum_p\sum_{\bm{k}}{\rm Tr}\left[A_1\mathcal{G}\cdots A_N\mathcal{G}\right]
\notag\\&\hspace{5mm}
=\frac{1}{V}\sum_{\bm{k}}\sum_{\{n_i\}}A_1^{(N,1)}\cdots A_N^{(N-1,N)}
\sum_{i}\frac{f(\epsilon_{n_i})}{\prod\limits_{j\neq i}(\epsilon_{n_i}-\epsilon_{n_j})},
\label{eq:corr}
\end{align}
where $A^{(i,j)}=\braket{n_i|A|n_j}$ is the matrix element between the Bloch states at $\bm{k}$, and the last factor is the divided difference of the Fermi distribution function $f(\epsilon_n)=f_n$ (the limit is taken for coinciding energies).
We thus obtain closed expressions, $D_{\alpha\beta}=D^{\rm oo}_{\alpha\beta}+D^{\rm os}_{\alpha\beta}+D^{\rm ss}_{\alpha\beta}$, according to the orbital (o) and spin (s) parts of the total velocity (see Supplemental Material~\cite{SM} for the details of the derivation).
The orbital-orbital part is
\begin{align}
&
D^{\rm oo}_{\alpha\beta}
=\epsilon_{\mu\nu\gamma}\frac{\hbar^3m_0}{160i}\bigg\{
\sum_{\mathcal{P}}\Big[
\cor{v^\mu,v^a,v^b,v^c,v^\nu}
\notag\\&\hspace{5mm}
-\cor{v^\mu,v^a,v^b,v^\nu,v^c}
\Big]
+\frac{1}{m_0}\sum_{\mathcal{C}}\delta_{ab}
\Big[
\cor{v^\mu,1,v^c,v^\nu}
\notag\\&\hspace{18mm}
+\cor{v^\mu,v^c,1,v^\nu}
-\cor{v^\mu,1,v^\nu,v^c}
\Big]
\bigg\},
\label{eq:Doo}
\end{align}
where $(a,b,c)$ runs over the six permutations ($\mathcal{P}$) or the three cyclic permutations ($\mathcal{C}$) of $(\alpha,\beta,\gamma)$, and the argument $1$ denotes the identity operator.
The terms with the Kronecker delta $\delta_{ab}$ arise from the $\bm{k}$ dependence of the velocity, $\partial_{k_a}v^b_{\bm{k}}=(\hbar/m_0)\delta_{ab}$.
The spin-spin part is
\begin{align}
&D^{\rm ss}_{\alpha\beta}
=\frac{\hbar m_0\kappa_s^2}{8i}\Bigl[
\epsilon_{\alpha\gamma\delta}\cor{\sigma_\gamma,v^\beta,\sigma_\delta}
\notag\\&\hspace{30mm}
+\epsilon_{\beta\gamma\delta}\cor{\sigma_\gamma,v^\alpha,\sigma_\delta}
\Bigr],
\label{eq:Dss}
\end{align}
and the orbital-spin cross part is
\begin{align}
D^{\rm os}_{\alpha\beta}
=\frac{m_0\kappa_s}{80}\Big[
\Lambda^{\gamma\beta}_{\sigma_\gamma,v^\alpha}
+\Lambda^{\gamma\alpha}_{\sigma_\gamma,v^\beta}
-4\Lambda^{\alpha\beta}_{\sigma_\gamma,v^\gamma}
\Big],
\label{eq:Dos}
\end{align}
with
\begin{align}
&
\Lambda^{ab}_{A,B}
=\hbar^2\bigg\{
\cor{A,v^a,v^b,B}
+\cor{A,v^b,v^a,B}
\notag\\&\hspace{15mm}
-\cor{A,v^a,B,v^b}
-\cor{A,v^b,B,v^a}
\notag\\&\hspace{20mm}
+\cor{A,B,v^a,v^b}
+\cor{A,B,v^b,v^a}
\notag\\&\hspace{25mm}
+\frac{\delta_{ab}}{m_0}\Big[
\cor{A,1,B}
+\cor{A,B,1}
\Big]
\bigg\}.
\label{eq:Lambda}
\end{align}
These expressions are the $q^3$ counterpart of the Bloch representation of the Fukuyama formula~\cite{Ogata2015,Ozaki2021}.
The interband matrix elements of the velocity, $v^\alpha_{nm}=i(\epsilon_n-\epsilon_m)\mathcal{A}^\alpha_{nm}/\hbar$ with the Berry connection $\mathcal{A}^\alpha_{nm}=i\braket{n|\partial_{k_\alpha}|m}$, bring the quantum geometry into $D_{\alpha\beta}$.
Since the divided difference vanishes at $T=0$ unless the energies $\epsilon_{n_i}$ straddle the Fermi energy, only the interband processes across the gap contribute in insulators, while Fermi-surface terms are added in metals.
Without the SOC, $D^{\rm os}_{\alpha\beta}$ and $D^{\rm ss}_{\alpha\beta}$ vanish, and only the orbital part remains.

\textit{Molecular limit}.---For a medium of nonoverlapping molecules with the number density $n_{\rm m}$, the total velocity is expanded in multipoles as $\bm{w}(\bm{q})=d\bm{\mathcal{P}}/dt+i\bm{q}\times\bm{\mathcal{M}}$, where $\bm{\mathcal{P}}$ ($\bm{\mathcal{M}}$) consists of the electric (magnetic) multipoles.
Since the time derivative cancels the energy denominator of $\Pi_{nm}$, the electric multipoles drop out of the static helicity difference in Eq.~(\ref{eq:helicity}), and only $\mathcal{M}_\beta=m_\beta-iq_\alpha M_{\alpha\beta}+i(\bm{q}\times\bm{t})_\beta+\cdots$ remains~\cite{SM}.
Here, $\bm{m}=\bm{m}^{\rm o}+\bm{m}^{\rm s}$ with $\bm{m}^{\rm o}=(\bm{r}\times\bm{v}-\bm{v}\times\bm{r})/4$ and $\bm{m}^{\rm s}=\kappa_s\bm{\sigma}$ is the magnetic dipole, $M_{\alpha\beta}$ is the (symmetric traceless) magnetic quadrupole, and $\bm{t}=(\bm{r}\times\bm{m}^{\rm o}-\bm{m}^{\rm o}\times\bm{r})/6+(\bm{r}\times\bm{m}^{\rm s})/2$ is the magnetic toroidal dipole (the factor $-e/c$ is omitted in these definitions).
We then find
\begin{align}
&
G_0=n_{\rm m}\frac{m_0}{3}\chi_{m_\alpha,t_\alpha},
\label{eq:molG0}
\\&
G_{\alpha\beta}
=-n_{\rm m}\frac{m_0}{4}\Big[
\chi_{m_\alpha,t_\beta}+\chi_{m_\beta,t_\alpha}-\frac{2}{3}\chi_{m_\gamma,t_\gamma}\delta_{\alpha\beta}
\notag\\&\hspace{25mm}
+\epsilon_{\alpha\gamma\delta}\chi_{m_\gamma,M_{\beta\delta}}
+\epsilon_{\beta\gamma\delta}\chi_{m_\gamma,M_{\alpha\delta}}\Big],
\label{eq:molGab}
\end{align}
where $\chi_{A,B}=\sum_{nm}\Pi_{nm}A_{nm}(B_{nm})^*$ is the static susceptibility of a molecule.
The chirality indicator is thus purely magnetic: it is the static cross susceptibility between the magnetic dipole (axial, TR odd) and the magnetic-toroidal dipole (polar, TR odd), whose inner product has the symmetry of the ETM.
No electric multipole appears, in contrast to the characteristic quantity of natural optical activity, ${\rm Im}[\braket{0|\bm{r}|e}\cdot\braket{e|\bm{m}|0}]$~\cite{Rosenfeld1929}; the static indicator measures a quantity different from the dynamical optical activity~\cite{Ma2015,Zhong2016,Ocana2023,Urru2025}.
In crystals, the role of the position operator $\bm{r}$ is played by the interband Berry connection $\bm{\mathcal{A}}_{nm}$, whose components do not commute, and contact terms of quantum-geometric origin are added to the multipole correlations~\cite{SM}.

\begin{figure}[t]
\includegraphics[width=\columnwidth]{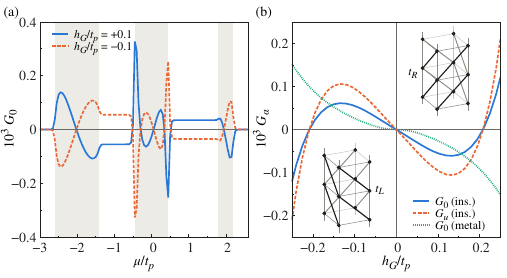}
\caption{\label{fig:tb}
Indicators of the square-tube model in units of $D_0$.
(a) $G_0$ versus the chemical potential for $h_G/t_p=+0.1$ (solid: right-handed) and $-0.1$ (dashed: left-handed).
The shaded regions represent the bands, and the gaps lie in between.
(b) $G_\alpha$ ($\alpha=0,u$) versus the chirality-inducing field $h_G$ in the insulating state ($\mu/t_p=-0.85$), and $G_0$ in the metallic state ($\mu=0$).
The insets show the model with the diagonal hopping $t_R$ ($h_G>0$) and its mirror image with $t_L$ ($h_G<0$), where the thin lines represent $t_z$ and $t_p$.
}
\end{figure}

\textit{Tight-binding demonstration}.---For a tight-binding model with the given Bloch matrix $h(\bm{k})$, $D_{\alpha\beta}$ is obtained by Eq.~\eqref{eq:Doo} with $\hbar v^a\to\partial_{k_a}h$ and $\hbar^2\delta_{ab}/m_0\to\partial_{k_a}\partial_{k_b}h$, supplemented by the terms with the third derivatives of $h(\bm{k})$~\cite{SM}.
The result coincides with the $q^2$ coefficient of Eq.~\eqref{eq:helicity}, in which $\bm{A}$ is taken into account through the Peierls phase.
To examine the indicators, we consider spinless electrons on a square tube with achiral atomic positions,
\begin{align}
\bm{r}_{l,m}=\left(\rho\cos\frac{\pi l}{2},\ \rho\sin\frac{\pi l}{2},\ ma\right),
\label{eq:site}
\end{align}
where $l=0,1,2,3$ represents the legs and $m$ the layers with the spacing $a$.
The Hamiltonian is
\begin{align}
&H=-\sum_{l,m}\biggl(
t_zc^\dagger_{l,m+1}c^{}_{l,m}+t_pc^\dagger_{l+1,m}c^{}_{l,m}
\notag\\&\hspace{5mm}
+t_Rc^\dagger_{l+1,m+1}c^{}_{l,m}+t_Lc^\dagger_{l-1,m+1}c^{}_{l,m}+{\rm h.c.}
\biggr),
\label{eq:H0}
\end{align}
where $t_z$ ($t_p$) is the hopping along (between) the legs, and $t_R$ ($t_L$) is the diagonal hopping ascending in the right-handed (left-handed) sense~\cite{Yoda2015,Hirakida2022,Hirakida2025}.
Only one of the diagonal hoppings is present: $t_R=h_G$ and $t_L=0$ for $h_G>0$, and $t_L=|h_G|$ and $t_R=0$ for $h_G<0$ [insets of Fig.~\ref{fig:tb}(b)].
Since mirror operations interchange $t_R$ and $t_L$, $h_G=t_R-t_L$ plays the role of a chirality-inducing field; the point group is $4/mmm$ for $h_G=0$ and $422$ for $h_G\neq0$.
The tubes are arranged with the density of one tube per cross-sectional area $S$ without intertube hopping.
We set $t_z/t_p=0.2$, $\rho/a=0.4$, and $k_{\rm B}T/t_p=0.02$, and measure $D_{\alpha\beta}$ in units of $D_0=m_0t_pa^4/\hbar^2S$, which is of order unity for $t_p\sim1$~eV and $a\sim5$~\AA.
The model has gaps at $1/4$ and $3/4$ fillings.

The results are summarized in Fig.~\ref{fig:tb}, and we have confirmed the following points: (i) $g_0$ vanishes within numerical accuracy, and only the components allowed by the point group $422$, $D_{xx}=D_{yy}$ and $D_{zz}$, are finite.
(ii) For $h_G=0$, all the components vanish, while they are finite for $h_G\neq0$ with the same  \textit{achiral} atomic positions; the chirality arises purely through the effect of the chirality-inducing field, $h_G$.
The band energies are invariant under $h_G\to-h_G$, and the handedness appears as the locking between the crystal angular momentum $j$ ($=0,\pm1,2$) about the tube axis and the wave number $k$: $\epsilon_{\pm1}(k)=-2t_z\cos ka\pm2h_G\sin ka$, while $\epsilon_0(k)$ and $\epsilon_2(k)$ are even in $k$.
(iii) All the components are odd functions of $h_G$, and $G_0\propto h_G$ for small $h_G$ in the insulating state [Fig.~\ref{fig:tb}(b)].
(iv) $G_0$ is finite also in the insulating states, where it takes a constant value independent of $\mu$ and of $T$ at sufficiently low temperatures [Fig.~\ref{fig:tb}(a)].
This is the interband contribution, consistent with the molecular limit, Eq.~\eqref{eq:molG0}.
(v) In the metallic states, the Fermi-surface contribution is added, and $G_0$ depends strongly on the filling and even changes sign.
The correspondence between the sign of the indicator and the handedness of the model depends on the details of the electronic state.

\textit{Summary}.---We have shown that the $q^3$ term of the static electromagnetic kernel provides thermodynamic indicators of electronic chirality ($G_0$) and gyrotropy ($G_{\alpha\beta}$).
They are equilibrium quantities defined without external fields, are conjugate to the current helicity, and are finite in insulators as well as in metals in contrast to the Edelstein effect.
The helicity representation, Eq.~\eqref{eq:helicity}, requires only the band energies and the matrix elements of the total velocity at $\bm{k}\pm\bm{q}/2$, and is directly applicable to first-principles and tight-binding calculations, while the Bloch representation clarifies the roles of the interband processes and the quantum geometry.
In the molecular limit, the chirality indicator is the static cross susceptibility between the magnetic dipole and the magnetic-toroidal dipole, which is distinct from the process involving the electric and magnetic dipoles in the natural optical activity.
The tight-binding model calculation shows that the indicator vanishes in the absence of the chirality-inducing field and responds to it as an order parameter.
Quantitative evaluations for real chiral and gyrotropic materials and the identification of experimental probes that couple to the current helicity are left for future studies.

\textit{Acknowledgments}.---The authors thank Takumi Sato, Atsuo Shitade, Rikuto Oiwa, Kazumasa Hattori, and Yoshihiko Togawa for fruitful discussions.
This research was supported by JSPS KAKENHI Grant Numbers JP23K03288, JP26K22299, and JP26K00661.

\bibliography{ref}

\clearpage
\onecolumngrid
\setcounter{equation}{0}
\setcounter{figure}{0}
\setcounter{table}{0}
\setcounter{section}{0}
\renewcommand{\theequation}{S\arabic{equation}}
\renewcommand{\thefigure}{S\arabic{figure}}
\renewcommand{\thetable}{S\arabic{table}}
\renewcommand{\thesection}{S\arabic{section}}

\begin{center}
{\large\bfseries Supplemental Material for\\ ``Thermodynamic indicators of electronic chirality and gyrotropy''}\\[2ex]
Hiroaki Kusunose$^1$ and Yuki Yanagi$^2$\\[1ex]
{\small\itshape $^1$Department of Physics, Meiji University, Kawasaki 214-8571, Japan\\
$^2$Liberal Arts and Sciences, Toyama Prefectural University, Imizu 939-0398, Japan}
\end{center}
\vspace{2ex}
This Supplemental Material provides the derivations and the details of the calculations omitted in the main text.
In Sec.~\ref{S-sec:kernel}, we derive the general form of the static electromagnetic kernel, Eqs.~\eqref{eq:P}, \eqref{eq:Kodd} and \eqref{eq:Keven}, from the transversality and the symmetry of the kernel, and count the independent components at each order in $\bm{q}$.
In Sec.~\ref{S-sec:green}, we expand the current-current correlation in $\bm{q}$ and express $D_{\alpha\beta}$ in terms of the Green functions, which is the starting point of the Bloch representation.
In Sec.~\ref{S-sec:bloch}, we carry out the Matsubara summation and derive the Bloch representation, Eqs.~\eqref{eq:Doo}--\eqref{eq:Lambda}.
In Sec.~\ref{S-sec:mol}, we give the multipole expansion of the total velocity, derive the molecular limit, Eqs.~\eqref{eq:molG0} and \eqref{eq:molGab}, and discuss its correspondence to the crystal.
In Sec.~\ref{S-sec:tb}, we present the formulation for tight-binding models, i.e., the total velocity with the Peierls phase and the counterpart of Eq.~\eqref{eq:Doo} written with the $\bm{k}$ derivatives of the Bloch matrix, and give the details of the square-tube model, including the components $D_{xx}$ and $D_{zz}$ that are not shown in the main text.

Equations, figures, and tables of the main text are referred to without the prefix S.
Gaussian units are used throughout, and repeated Greek indices are summed over.

\section{General form of the static electromagnetic kernel}\label{S-sec:kernel}

We first derive Eq.~\eqref{eq:P}.
Considering the minimal coupling with the vector potential $\bm{A}(\bm{r})$ and the Zeeman term, we obtain
\begin{align}
H[\bm{A}]=H+H_1+H_2,
\quad
H_1=\frac{e}{c}\sum_{\bm{q}}\bm{A}_{\bm{q}}\cdot\bm{w}(-\bm{q}),
\quad
H_2=\frac{e^2}{2m_0c^2}\bm{A}^2(\bm{r}),
\label{S-eq:HA}
\end{align}
where $\bm{w}(\bm{q})$ is given by Eq.~\eqref{eq:w} and $\bm{A}(\bm{r})=\sum_{\bm{q}}\bm{A}_{\bm{q}}e^{i\bm{q}\cdot\bm{r}}$ ($\bm{A}_{-\bm{q}}=\bm{A}_{\bm{q}}^*$).

Let $\ket{a}$ be the eigenstates of $H$ with the energies $\epsilon_a$ and $f_a=f(\epsilon_a)$.
Expanding $\Omega=-k_{\rm B}T\,{\rm Tr}\ln[1+e^{-(H[\bm{A}]-\mu)/k_{\rm B}T}]$ to the second order in $\bm{A}$, we have
\begin{align}
\Omega^{(2)}
=\sum_a f_a\braket{a|H_2|a}
+\frac{1}{2}\sum_{ab}\frac{f_a-f_b}{\epsilon_a-\epsilon_b}
\braket{a|H_1|b}\braket{b|H_1|a},
\label{S-eq:Om2}
\end{align}
where the ratio is read as $\partial f/\partial\epsilon$ for $\epsilon_a=\epsilon_b$.
The first-order term $\sum_af_a\braket{a|H_1|a}$ vanishes, as there is no current in equilibrium.

We take $\ket{a}=\ket{\psi_{n\bm{k}}}$ with $\psi_{n\bm{k}}(\bm{r})=e^{i\bm{k}\cdot\bm{r}}u_{n\bm{k}}(\bm{r})$ normalized in the volume $V$, and consider $\bm{A}_{\bm{q}}$ with $\bm{q}$ much smaller than the reciprocal lattice vectors.
In the first term of Eq.~\eqref{S-eq:Om2}, $\sum_af_a\braket{a|e^{i(\bm{q}+\bm{q}')\cdot\bm{r}}|a}=N_e\delta_{\bm{q}+\bm{q}',\bm{0}}$, which gives the diamagnetic term,
\begin{align}
\sum_af_a\braket{a|H_2|a}=\frac{V}{2c^2}\sum_{\bm{q}}\frac{e^2n_e}{m_0}\delta_{\alpha\beta}A^\alpha_{-\bm{q}}A^\beta_{\bm{q}}.
\label{S-eq:dia}
\end{align}
In the second term, $\bm{w}(-\bm{q})$ carries the factor $e^{i\bm{q}\cdot\bm{r}}$, so that $\braket{b|\bm{w}(-\bm{q})|a}$ is finite only for the wave vectors $\bm{k}_b=\bm{k}_a+\bm{q}$, and then $\braket{a|\bm{w}(-\bm{q}')|b}$ only for $\bm{q}'=-\bm{q}$.
Writing $\bm{k}_a=\bm{k}_-$ and $\bm{k}_b=\bm{k}_+$ with $\bm{k}_\pm=\bm{k}\pm\bm{q}/2$, i.e., $a=(n,\bm{k}_-)$ and $b=(m,\bm{k}_+)$, we obtain from Eqs.~\eqref{S-eq:HA} and \eqref{S-eq:Om2},
\begin{align}
\frac{1}{2}\sum_{ab}\frac{f_a-f_b}{\epsilon_a-\epsilon_b}
\braket{a|H_1|b}\braket{b|H_1|a}
=\frac{e^2}{2c^2}\sum_{\bm{q}}A^\alpha_{-\bm{q}}A^\beta_{\bm{q}}
\sum_{\bm{k}}\sum_{nm}\frac{f_{n-}-f_{m+}}{\epsilon_{n-}-\epsilon_{m+}}
\braket{\psi_{n\bm{k}_-}|w^\alpha(\bm{q})|\psi_{m\bm{k}_+}}
\braket{\psi_{m\bm{k}_+}|w^\beta(-\bm{q})|\psi_{n\bm{k}_-}}.
\label{S-eq:para}
\end{align}
Comparing Eqs.~\eqref{S-eq:dia} and \eqref{S-eq:para} with Eq.~\eqref{eq:Omega2}, we find $K_{\alpha\beta}(\bm{q})=e^2[(n_e/m_0)\delta_{\alpha\beta}+P_{\alpha\beta}(\bm{q})]$ with
\begin{align}
P_{\alpha\beta}(\bm{q})
=-\frac{1}{V}\sum_{\bm{k}}\sum_{nm}\Pi_{nm}
\braket{\psi_{n\bm{k}_-}|w^\alpha(\bm{q})|\psi_{m\bm{k}_+}}
\braket{\psi_{m\bm{k}_+}|w^\beta(-\bm{q})|\psi_{n\bm{k}_-}},
\qquad
\Pi_{nm}=-\frac{f_{n-}-f_{m+}}{\epsilon_{n-}-\epsilon_{m+}}.
\label{S-eq:Ppsi}
\end{align}

Extracting the plane-wave factors, $\braket{\psi_{n\bm{k}_-}|\bm{w}(\bm{q})|\psi_{m\bm{k}_+}}=\braket{n_-|\bm{w}_{\bm{k}}(\bm{q})|m_+}$ with $\bm{w}_{\bm{k}}(\bm{q})=e^{-i\bm{k}_-\cdot\bm{r}}\bm{w}(\bm{q})e^{i\bm{k}_+\cdot\bm{r}}$ and $\ket{n_\pm}=\ket{u_{n\bm{k}_\pm}}$, and similarly $\braket{\psi_{m\bm{k}_+}|\bm{w}(-\bm{q})|\psi_{n\bm{k}_-}}=\braket{m_+|\bm{w}_{\bm{k}}(-\bm{q})|n_-}$, since $\bm{q}\to-\bm{q}$ interchanges $\bm{k}_+$ and $\bm{k}_-$.
Equation~\eqref{S-eq:Ppsi} then becomes Eq.~\eqref{eq:P}.
With $\bm{v}_{\bm{k}}\equiv e^{-i\bm{k}\cdot\bm{r}}\bm{v}e^{i\bm{k}\cdot\bm{r}}=\bm{v}+\hbar\bm{k}/m_0=\hbar^{-1}\partial H_{\bm{k}}/\partial\bm{k}$ for $H_{\bm{k}}=e^{-i\bm{k}\cdot\bm{r}}He^{i\bm{k}\cdot\bm{r}}$, the two orderings in the anticommutator of Eq.~\eqref{eq:w} give $\bm{v}_{\bm{k}_-}$ and $\bm{v}_{\bm{k}_+}$, and the plane-wave factors cancel in the spin term,
\begin{align}
\bm{w}_{\bm{k}}(\bm{q})
=\frac{1}{2}\left(\bm{v}_{\bm{k}_-}+\bm{v}_{\bm{k}_+}\right)+i\kappa_s\bm{q}\times\bm{\sigma}
=\bm{v}_{\bm{k}}+i\kappa_s\bm{q}\times\bm{\sigma},
\label{S-eq:wk}
\end{align}
where the last equality holds because $\bm{v}_{\bm{k}}$ is linear in $\bm{k}$.

Next, we derive Eqs.~\eqref{eq:Kodd} and \eqref{eq:Keven} from the transversality, $q_\alpha K_{\alpha\beta}(\bm{q})=K_{\alpha\beta}(\bm{q})q_\beta=0$, and the relations $K_{\alpha\beta}(\bm{q})=K_{\beta\alpha}(-\bm{q})=K_{\alpha\beta}^*(-\bm{q})$, by which the part even (odd) in $\bm{q}$ is real symmetric (purely imaginary antisymmetric) with respect to $(\alpha,\beta)$.
Then, we decompose $K_{\alpha\beta}(\bm{q})$ into the parts even and odd in $\bm{q}$, $K=K^{\rm even}+K^{\rm odd}$.
Since the transversality holds for all $\bm{q}$, it is satisfied by $K^{\rm even}$ and $K^{\rm odd}$ separately.

\textbf{Odd part.} $K^{\rm odd}$ is antisymmetric and purely imaginary.
An antisymmetric tensor in three dimensions is uniquely written as
\begin{align}
K^{\rm odd}_{\alpha\beta}(\bm{q})=i\epsilon_{\alpha\beta\gamma}c_\gamma(\bm{q}),
\end{align}
with a real vector $\bm{c}(\bm{q})$ odd in $\bm{q}$.
The transversality reads $q_\alpha K^{\rm odd}_{\alpha\beta}=i(\bm{c}\times\bm{q})_\beta=0$, so that $\bm{c}$ must be parallel to $\bm{q}$.
Setting $\bm{c}(\bm{q})=2c^2r_eG(\bm{q})\bm{q}$, we obtain Eq.~\eqref{eq:Kodd}, where $G(\bm{q})$ is real and even in $\bm{q}$.
Under the spatial symmetry with symmetry operations $R$, $\epsilon_{\alpha\beta\gamma}$ transforms with $\det R$, and hence,
\begin{align}
G(R\bm{q})=(\det R)G(\bm{q}),
\end{align}
i.e., $G(\bm{q})$ is a pseudoscalar function.
The expansion coefficients in $G(\bm{q})=g_0+D_{\alpha\beta}q_\alpha q_\beta+\cdots$ transform as $g_0\to(\det R)g_0$ and $D\to(\det R)RDR^{\rm T}$; $g_0$ is a pseudoscalar and $D_{\alpha\beta}$ is a symmetric axial tensor of rank 2.
Although the antisymmetric odd part could formally contain a polar-vector (electric-dipole type) component, it is forbidden at all orders by the condition $\bm{c}\parallel\bm{q}$.

\textbf{Even part.} $K^{\rm even}$ is real symmetric and, by the transversality, has components only in the plane perpendicular to $\bm{q}$.
The matrix $Q_{\alpha\beta}\equiv\epsilon_{\alpha\gamma\beta}q_\gamma$ ($Q\bm{x}=\bm{q}\times\bm{x}$) satisfies $QQ^{\rm T}=q^2P_\perp$ with the projection $P_\perp$ onto the plane.
Defining
\begin{align}
\chi_{\alpha\beta}(\bm{q})\equiv-\frac{1}{c^2q^4}\big[Q^{\rm T}K^{\rm even}(\bm{q})Q\big]_{\alpha\beta},
\end{align}
we have $-c^2Q\chi Q^{\rm T}=q^{-4}QQ^{\rm T}K^{\rm even}QQ^{\rm T}=P_\perp K^{\rm even}P_\perp=K^{\rm even}$, which is Eq.~\eqref{eq:Keven}.
$\chi_{\alpha\beta}(\bm{q})$ can be taken real symmetric and even in $\bm{q}$; its components along $\bm{q}$ do not contribute to $K^{\rm even}$, corresponding to the fact that only the response to $\bm{B}_{\bm{q}}\perp\bm{q}$ is meaningful.
The transversality gives $K(\bm{0})=0$, and $K^{\rm even}$ starts from the order $q^2$, whose coefficient is the uniform susceptibility $\chi_{\alpha\beta}$ (a symmetric polar tensor with six components).

\textbf{Number of components.} As the kernel is even under time reversal, $G(\bm{q})$ and $\chi_{\alpha\beta}(\bm{q})$ are time-reversal-even quantities.
The independent components are thus limited to one at the order $q^1$ ($g_0$), six at $q^2$ ($\chi_{\alpha\beta}$), and six at $q^3$ ($D_{\alpha\beta}$).

\section{Green-function representation}\label{S-sec:green}

Contracting Eq.~\eqref{eq:Kodd} with $\epsilon_{\alpha\beta\gamma}\hat{q}_\gamma$ gives
\begin{align}
G(\bm{q})=\frac{1}{4ic^2r_eq}\epsilon_{\alpha\beta\gamma}\hat{q}_\gamma K_{\alpha\beta}(\bm{q}),
\label{S-eq:GfromK}
\end{align}
to which $K^{\rm even}$ and the diamagnetic term do not contribute as they are symmetric in $(\alpha,\beta)$.
Hence $D_{\alpha\beta}$ is extracted from the $q^3$ coefficient of $P_{\alpha\beta}(\bm{q})$ as
\begin{align}
D_{\alpha\beta}=\epsilon_{\mu\nu\gamma}
\frac{m_0}{40i}
\frac{\partial^3P_{\mu\nu}(\bm{q})}{\partial q_\gamma\partial q_\alpha\partial q_\beta}\bigg|_{\bm{q}=\bm{0}}.
\end{align}
The current-current correlation, Eq.~\eqref{eq:P}, is equivalently written as
\begin{align}
P_{\alpha\beta}(\bm{q})=\int_k{\rm Tr}\big[w^\alpha_{\bm{k}}(\bm{q})\mathcal{G}(\bm{k}_+)w^\beta_{\bm{k}}(-\bm{q})\mathcal{G}(\bm{k}_-)\big],
\label{S-eq:PG}
\end{align}
where $\int_k\equiv(k_{\rm B}T/V)\sum_p\sum_{\bm{k}}$ is a shorthand for the Matsubara and wave-vector sums, and $\mathcal{G}(\bm{k})\equiv(z-H_{\bm{k}})^{-1}$ with $z=i\omega_p+\mu$ is the Matsubara Green function (resolvent), which is diagonal in the Bloch states, $\mathcal{G}_{nm}=\delta_{nm}(z-\epsilon_{n\bm{k}})^{-1}$.
We expand $\mathcal{G}(\bm{k}_\pm)$ in Eq.~\eqref{S-eq:PG} with respect to $\bm{q}$.
Writing $\partial_a\equiv\partial/\partial k_a$ and $\mathcal{G}\equiv \mathcal{G}(\bm{k})$, and noting that $H_{\bm{k}}$ is quadratic in $\bm{k}$ ($\partial_bv^a_{\bm{k}}=\hbar\delta_{ab}/m_0$), we have the exact operator identities,
\begin{align}
\partial_a\mathcal{G}=\hbar\mathcal{G}v^a\mathcal{G},\qquad
\partial_a\partial_b\mathcal{G}=\hbar^2\big(\mathcal{G}v^a\mathcal{G}v^b\mathcal{G}+\mathcal{G}v^b\mathcal{G}v^a\mathcal{G}\big)+\frac{\hbar^2}{m_0}\delta_{ab}\mathcal{G}^2,
\label{S-eq:dG}
\end{align}
by which all the $\bm{k}$ derivatives are rewritten as products of the Green functions and velocities.
Decomposing $D_{\alpha\beta}=D^{\rm oo}_{\alpha\beta}+D^{\rm ss}_{\alpha\beta}+D^{\rm os}_{\alpha\beta}$ according to the orbital (o) and spin (s) parts of the total velocity, we obtain
\begin{align}
&
D^{\rm oo}_{\alpha\beta}=\epsilon_{\gamma\mu\nu}\frac{m_0}{160i}\int_k\Big\{{\rm Tr}\big[v^\mu(\partial_\alpha\partial_\beta\partial_\gamma \mathcal{G})v^\nu \mathcal{G}\big]
-{\rm Tr}\big[v^\mu(\partial_\alpha\partial_\beta \mathcal{G})v^\nu(\partial_\gamma \mathcal{G})\big]\nonumber\\&\hspace{2.8cm}
-{\rm Tr}\big[v^\mu(\partial_\beta\partial_\gamma \mathcal{G})v^\nu(\partial_\alpha \mathcal{G})\big]
-{\rm Tr}\big[v^\mu(\partial_\gamma\partial_\alpha \mathcal{G})v^\nu(\partial_\beta \mathcal{G})\big]\Big\},
\label{S-eq:Doo}
\\&
D^{\rm ss}_{\alpha\beta}=\frac{\hbar m_0\kappa_s^2}{8i}\Big\{\epsilon_{\alpha\gamma\delta}\int_k{\rm Tr}\big[\sigma_\gamma \mathcal{G}v^\beta \mathcal{G}\sigma_\delta \mathcal{G}\big]+\epsilon_{\beta\gamma\delta}\int_k{\rm Tr}\big[\sigma_\gamma \mathcal{G}v^\alpha \mathcal{G}\sigma_\delta \mathcal{G}\big]\Big\},
\label{S-eq:Dss}
\\&
D^{\rm os}_{\alpha\beta}=\frac{m_0\kappa_s}{80}\Big[\Lambda^{\gamma\beta}_{\sigma_\gamma,v^\alpha}+\Lambda^{\gamma\alpha}_{\sigma_\gamma,v^\beta}-4\Lambda^{\alpha\beta}_{\sigma_\gamma,v^\gamma}\Big],\label{S-eq:Dos}
\end{align}
where
\begin{align}
\Lambda^{ab}_{A,B}\equiv\int_k\Big\{{\rm Tr}\big[A(\partial_a\partial_b\mathcal{G})B\mathcal{G}\big]-{\rm Tr}\big[A(\partial_a\mathcal{G})B(\partial_b\mathcal{G})\big]-{\rm Tr}\big[A(\partial_b\mathcal{G})B(\partial_a\mathcal{G})\big]+{\rm Tr}\big[A\mathcal{G}B(\partial_a\partial_b\mathcal{G})\big]\Big\},
\label{S-eq:Lambda}
\end{align}
is symmetric in $(a,b)$, and $\Lambda^{ab}_{A,B}/8$ is the coefficient of $q_aq_b$ in $\int_k{\rm Tr}[A\mathcal{G}(\bm{k}_+)B\mathcal{G}(\bm{k}_-)]$.
The indicators are obtained by $G_0=D_{\alpha\alpha}/3$ and $G_{\alpha\beta}=D_{\alpha\beta}-G_0\delta_{\alpha\beta}$.

\textbf{Remarks.} (i) $D^{\rm oo}$, $D^{\rm ss}$, and $D^{\rm os}$ are the contributions of the orbital currents, the spin magnetization currents, and their cross term, respectively. As the spin part of the total velocity contains one power of $q$, the number of $\bm{k}$ derivatives required for the $q^3$ term is three, two, and one for $D^{\rm oo}$, $D^{\rm os}$, and $D^{\rm ss}$.
(ii) By Eq.~\eqref{S-eq:dG}, each derivative corresponds to the insertion of a velocity; e.g., the leading terms of $D^{\rm ss}$ and $D^{\rm oo}$ are the correlations of two spins and one velocity, and of five velocities, respectively. The terms proportional to $m_0^{-1}$ are the corrections due to the $\bm{k}$ dependence of the velocity.
(iii) The imaginary unit in front extracts the imaginary part of the traces remaining after the antisymmetrization, and all of $D^{\rm oo}$, $D^{\rm os}$, and $D^{\rm ss}$ are real.
(iv) Without the SOC, the spin trace can be taken separately; $D^{\rm os}$ vanishes by ${\rm Tr}\bm{\sigma}=0$, and $D^{\rm ss}$ by ${\rm Tr}[\sigma_\alpha\sigma_\beta]\propto\delta_{\alpha\beta}$. The spin contributes to $D_{\alpha\beta}$ only in the presence of the SOC.

\section{Bloch representation}\label{S-sec:bloch}

Carrying out the Matsubara summation, Eqs.~\eqref{S-eq:Doo}--\eqref{S-eq:Dos} are expressed in terms of the matrix elements $A^{(i,j)}=\braket{n_i|A|n_j}$ between the Bloch states at $\bm{k}$ and the energies $\epsilon_n\equiv\epsilon_{n\bm{k}}$.
The energy dependence is summarized in the divided difference of the Fermi distribution function,
\begin{align}
f[1,\cdots,N]
\equiv
k_{\rm B}T\sum_p\prod_{i=1}^{N}\frac{1}{i\omega_p+\mu-\epsilon_{n_i}}
=\sum_{i}\frac{f(\epsilon_{n_i})}{\prod_{j\neq i}(\epsilon_{n_i}-\epsilon_{n_j})}
\qquad(N\geq2),
\label{S-eq:dd}
\end{align}
where the limit is taken for coinciding arguments. We also use the same symbol for general arguments, $f[x_1,\cdots,x_N]=\sum_if(x_i)/\prod_{j\neq i}(x_i-x_j)$, e.g., $f[x,x]=f'(x)$; $\Pi_{nm}$ in Eq.~\eqref{eq:P} corresponds to $-f[\epsilon_{n-},\epsilon_{m+}]$.
Introducing the band correlator of operators, $A_1,\cdots,A_N$,
\begin{align}
\cor{A_1,\cdots,A_N}\equiv\frac{k_{\rm B}T}{V}\sum_p\sum_{\bm{k}}{\rm Tr}\left[A_1\mathcal{G}\cdots A_N\mathcal{G}\right]
=\frac{1}{V}\sum_{\bm{k}}\sum_{\{n_i\}}A_1^{(N,1)}\cdots A_N^{(N-1,N)}f[1,\cdots,N],
\label{S-eq:corr}
\end{align}
we obtain
\begin{align}
&
D^{\rm oo}_{\alpha\beta}=\epsilon_{\gamma\mu\nu}\frac{\hbar^3m_0}{160i}\bigg\{
\sum_{\mathcal{P}}\Big[\cor{v^\mu,v^a,v^b,v^c,v^\nu}-\cor{v^\mu,v^a,v^b,v^\nu,v^c}\Big]
\notag\\&\hspace{2cm}
+\frac{1}{m_0}\sum_{\mathcal{C}}\delta_{ab}\Big[\cor{v^\mu,1,v^c,v^\nu}+\cor{v^\mu,v^c,1,v^\nu}-\cor{v^\mu,1,v^\nu,v^c}\Big]\bigg\},
\label{S-eq:DooB}
\\&
D^{\rm ss}_{\alpha\beta}=\frac{\hbar m_0\kappa_s^2}{8i}\Big\{\epsilon_{\alpha\gamma\delta}\cor{\sigma_\gamma,v^\beta,\sigma_\delta}+\epsilon_{\beta\gamma\delta}\cor{\sigma_\gamma,v^\alpha,\sigma_\delta}\Big\},
\label{S-eq:DssB}
\\&
\Lambda^{ab}_{A,B}=\hbar^2\bigg\{\cor{A,v^a,v^b,B}+\cor{A,v^b,v^a,B}-\cor{A,v^a,B,v^b}-\cor{A,v^b,B,v^a}\notag\\&\hspace{2cm}
+\cor{A,B,v^a,v^b}+\cor{A,B,v^b,v^a}
+\frac{\delta_{ab}}{m_0}\Big[\cor{A,1,B}+\cor{A,B,1}\Big]\bigg\},
\label{S-eq:LambdaB}
\end{align}
where $\sum_{\mathcal{P}}$ is the sum over the six permutations $(a,b,c)$ of $(\alpha,\beta,\gamma)$, $\sum_{\mathcal{C}}$ is the sum over the three cyclic permutations $(a,b,c)$ of $(\alpha,\beta,\gamma)$, i.e., $\sum_{\mathcal{C}}\delta_{ab}X^c=\delta_{\alpha\beta}X^\gamma+\delta_{\beta\gamma}X^\alpha+\delta_{\gamma\alpha}X^\beta$ with the Kronecker delta $\delta_{ab}$ from $\partial_av^b=(\hbar/m_0)\delta_{ab}$, and the argument $1$ denotes the identity operator.
$D^{\rm os}_{\alpha\beta}$ is obtained by substituting Eq.~\eqref{S-eq:LambdaB} into Eq.~\eqref{S-eq:Dos}.
For example, the spin part is the triple band sum $\cor{\sigma_\gamma,v^\beta,\sigma_\delta}=\frac{1}{V}\sum_{\bm{k}}\sum_{n_1n_2n_3}\sigma_\gamma^{(3,1)}(v^\beta)^{(1,2)}\sigma_\delta^{(2,3)}f[1,2,3]$.

\textbf{Derivation.} Differentiating Eq.~\eqref{S-eq:dG} once more, we have
\begin{align}
\partial_a\partial_b\partial_c\mathcal{G}=\hbar^3\sum_{\mathcal{P}}\mathcal{G}v^a\mathcal{G}v^b\mathcal{G}v^c\mathcal{G}
+\frac{\hbar^3}{m_0}\Big[\delta_{ab}\big(\mathcal{G}^2v^c\mathcal{G}+\mathcal{G}v^c\mathcal{G}^2\big)+\delta_{bc}\big(\mathcal{G}^2v^a\mathcal{G}+\mathcal{G}v^a\mathcal{G}^2\big)+\delta_{ca}\big(\mathcal{G}^2v^b\mathcal{G}+\mathcal{G}v^b\mathcal{G}^2\big)\Big].
\end{align}
Substituting this and Eq.~\eqref{S-eq:dG} into Eqs.~\eqref{S-eq:Doo}--\eqref{S-eq:Lambda}, all the $\bm{k}$ derivatives are eliminated, and each term takes the form of Eq.~\eqref{S-eq:corr}, where $\mathcal{G}^2$ is regarded as $\mathcal{G}\cdot1\cdot \mathcal{G}$.
Inserting $\mathcal{G}=\sum_n\ket{n}(i\omega_p+\mu-\epsilon_n)^{-1}\bra{n}$, the frequency dependence appears only through $\prod_i(i\omega_p+\mu-\epsilon_{n_i})^{-1}$, which decays sufficiently fast for $N\geq2$; converting the Matsubara sum into a contour integral with $f(z)$ and deforming the contour around the poles at $z=\epsilon_{n_i}$ yields Eq.~\eqref{S-eq:dd}.
For coinciding energies, higher-order poles give derivatives of $f$, $f[x,\cdots,x]=f^{(N-1)}(x)/(N-1)!$.
Numerically, the divided difference is evaluated by the recursion $f[x_1,\cdots,x_N]=\{f[x_2,\cdots,x_N]-f[x_1,\cdots,x_{N-1}]\}/(x_N-x_1)$ for the arguments sorted in ascending order, with the derivative used only when $x_1=x_N$.

\textbf{Remarks.} (i) Quantum geometry: The matrix elements of the velocity are $v^a_{nm}=\hbar^{-1}[\partial_a\epsilon_n\delta_{nm}+i(\epsilon_n-\epsilon_m)\mathcal{A}^a_{nm}]$ with the Berry connection $\mathcal{A}^a_{nm}=i\braket{n|\partial_a|m}$, through whose interband components the quantum geometry enters $D_{\alpha\beta}$.
(ii) Insulators and metals: The divided difference vanishes at $T=0$ when all its arguments are on the occupied side or all on the unoccupied side. In insulators, only the sets of bands straddling the gap contribute. In metals, Fermi-surface terms containing $f'$, $f''$, \dots\ arise from coinciding arguments at the Fermi energy.
(iii) Degeneracy: The divided difference collects the terms of the type $(f_n-f_m)/(\epsilon_n-\epsilon_m)^k$ in the ordinary band representation, and degenerate sets are automatically treated as the limit.
(iv) Band truncation: Equation~\eqref{S-eq:dG} and the transversality rely on the completeness of all bands. In calculations with a finite number of bands, the cancellation with the $m_0^{-1}$ terms may be violated, and the convergence with respect to the number of bands must be examined; in this respect, the helicity representation with a double band sum is easier to handle.
(v) Relation to the susceptibility: The present expressions are the $q^3$ counterpart of the Bloch representation of the Fukuyama formula for the $q^2$ term~\cite{Ogata2015,Ozaki2021}. For band theories of spatial dispersion, see Ref.~\cite{Malashevich2010} for the dynamical $q^1$ term and Refs.~\cite{Ocana2023,Urru2025} for the multipole description.

\section{Molecular limit}\label{S-sec:mol}

\subsection{Multipoles}

The magnetic dipole $\bm{m}$, the magnetic quadrupole $M_{\alpha\beta}$, and the magnetic toroidal dipole $\bm{t}$ are defined by
\begin{align}
&
\bm{m}=\bm{m}^{\rm o}+\bm{m}^{\rm s},
\qquad
\bm{m}^{\rm o}=\frac{1}{4}(\bm{r}\times\bm{v}-\bm{v}\times\bm{r}),
\qquad
\bm{m}^{\rm s}=\kappa_s\bm{\sigma},
\\&
M_{\alpha\beta}=\frac{1}{6}\Big(\big\{r_\alpha,m^{\rm o}_\beta\big\}+\big\{r_\beta,m^{\rm o}_\alpha\big\}\Big)+\frac{1}{2}\big(r_\alpha m^{\rm s}_\beta+r_\beta m^{\rm s}_\alpha\big)-\frac{\delta_{\alpha\beta}}{3}\bm{r}\cdot\bm{m}^{\rm s},
\\&
\bm{t}=\frac{1}{6}\big(\bm{r}\times\bm{m}^{\rm o}-\bm{m}^{\rm o}\times\bm{r}\big)+\frac{1}{2}\bm{r}\times\bm{m}^{\rm s},
\label{S-eq:molmult}
\end{align}
where $\bm{v}$ includes the anomalous velocity.
$M_{\alpha\beta}$ is symmetric and traceless.
These are the symmetric traceless and antisymmetric parts of the first moment of the magnetic dipole,
\begin{align}
\frac{1}{3}\big\{r_\alpha,m^{\rm o}_\beta\big\}+r_\alpha m^{\rm s}_\beta
=M_{\alpha\beta}+\epsilon_{\alpha\beta\gamma}t_\gamma+\frac{\delta_{\alpha\beta}}{3}\bm{r}\cdot\bm{m}^{\rm s}.
\label{S-eq:moment}
\end{align}
The factor $-e/c$ is not included in the definitions; the physical magnetic moment is $-(e/c)\bm{m}$.
The coefficients are chosen to match the coupling in the Poincar\'e gauge, $H_1=(e/c)[\bm{m}\cdot\bm{B}+M_{\alpha\beta}\partial_\alpha B_\beta+\bm{t}\cdot(\bm{\nabla}\times\bm{B})+\cdots]$.

\subsection{Derivation of Eqs.~(\ref{eq:molG0}) and (\ref{eq:molGab})}

\textbf{Step 1: Molecular limit.} Setting the cell-periodic part of the Bloch state at $\bm{k}$ as $e^{-i\bm{k}\cdot\bm{r}}\ket{\phi_n}$ with the molecular orbital $\ket{\phi_n}$ of the energy $E_n$, the matrix elements of the total velocity become $\braket{n_-|\bm{w}_{\bm{k}}(\bm{q})|m_+}\to\braket{\phi_n|\bm{w}(\bm{q})|\phi_m}$, independent of $\bm{k}$.
The bands are flat, $\Pi_{nm}=-(f_n-f_m)/(E_n-E_m)$, and $V^{-1}\sum_{\bm{k}}\to n_{\rm m}$.
Equation~\eqref{eq:helicity} then becomes a sum over the states of a single molecule.

\textbf{Step 2: Multipole expansion of the total velocity.} For the components perpendicular to $\bm{q}$, the total velocity is written as
\begin{align}
\bm{w}(\bm{q})=\frac{d\bm{\mathcal{P}}(\bm{q})}{dt}+i\bm{q}\times\bm{\mathcal{M}}(\bm{q}),
\qquad
\bm{\mathcal{P}}(\bm{q})=\bm{r}-\frac{i}{2}\bm{r}(\bm{q}\cdot\bm{r})+\cdots,
\qquad
\mathcal{M}_\beta(\bm{q})=m_\beta-iq_\alpha M_{\alpha\beta}+i(\bm{q}\times\bm{t})_\beta+\cdots,
\label{S-eq:wmult}
\end{align}
with $dX/dt\equiv(i/\hbar)[H,X]$; the trace term of Eq.~\eqref{S-eq:moment} is parallel to $\bm{q}$ and omitted.
This is the molecular version of ``current $=$ time derivative of polarization $+$ curl of magnetization'' divided by the charge $-e$; $\bm{\mathcal{P}}$ ($\bm{\mathcal{M}}$) contains the electric (magnetic) multipoles in order.
For example, at the first order in $q$, the symmetric part of the orbital term $-\frac{i}{2}\{\bm{v},\bm{q}\cdot\bm{r}\}$ is the time derivative of the electric quadrupole, $-\frac{i}{2}\frac{d}{dt}[\bm{r}(\bm{q}\cdot\bm{r})]$, and its antisymmetric part is $i\bm{q}\times\bm{m}^{\rm o}$, which is combined with the spin part $i\kappa_s\bm{q}\times\bm{\sigma}=i\bm{q}\times\bm{m}^{\rm s}$ into the magnetic-dipole term.

\textbf{Step 3: Only the magnetization remains in the static response.} The matrix element of the time derivative is $(dX/dt)_{nm}=\frac{i}{\hbar}(E_n-E_m)X_{nm}$, which cancels the energy denominator of $\Pi_{nm}$.
The terms of the electric multipoles therefore contribute not as responses via excited states but only as equal-time commutators in the ground state.
In a molecule, $\bm{\mathcal{P}}$ is a function of the position $\bm{r}$ alone and its components commute with each other, so that this contribution does not remain in the helicity difference.
Keeping only the magnetization term and using $\hat{\bm{e}}_\pm\cdot(\bm{q}\times\bm{\mathcal{M}})=\pm iq\mathcal{M}^\pm$ with $\mathcal{M}^\pm\equiv\hat{\bm{e}}_\pm\cdot\bm{\mathcal{M}}$, we obtain
\begin{align}
G(\bm{q})=-\frac{n_{\rm m}m_0q}{4}\sum_{nm}\Pi_{nm}\Big[\big|\mathcal{M}^+_{nm}(\bm{q})\big|^2-\big|\mathcal{M}^-_{nm}(\bm{q})\big|^2\Big].
\label{S-eq:Gmol}
\end{align}
In the molecular limit, $G(\bm{q})$ is the difference of the static susceptibilities to the left and right circular components of the magnetization $\bm{\mathcal{M}}(\bm{q})$.

\textbf{Step 4: Expansion in $q$.} We substitute $\mathcal{M}_\beta=m_\beta-iq_\alpha N_{\alpha\beta}$ with $N_{\alpha\beta}\equiv M_{\alpha\beta}+\epsilon_{\alpha\beta\gamma}t_\gamma$ into Eq.~\eqref{S-eq:Gmol}, and use $|a_+|^2-|a_-|^2=-i\hat{\bm{q}}\cdot(\bm{a}\times\bm{a}^*)$ and the static susceptibility $\chi_{A,B}=\sum_{nm}\Pi_{nm}A_{nm}(B_{nm})^*$ with $A_{nm}=\braket{\phi_n|A|\phi_m}$.
The dipole-dipole term (of the order $q^1$ in $G$) vanishes since $\chi_{m_\alpha,m_\beta}$ is symmetric in $(\alpha,\beta)$, corresponding to $g_0=0$.
The cross term between the dipole and $N_{\alpha\beta}$ gives $-(n_{\rm m}m_0q^2/2)\hat{q}_\alpha\hat{q}_\beta\epsilon_{\alpha\gamma\delta}\chi_{m_\gamma,N_{\beta\delta}}$, and hence,
\begin{align}
D_{\alpha\beta}=-\frac{n_{\rm m}m_0}{4}\Big[\epsilon_{\alpha\gamma\delta}\chi_{m_\gamma,M_{\beta\delta}}+\epsilon_{\beta\gamma\delta}\chi_{m_\gamma,M_{\alpha\delta}}
+\chi_{m_\alpha,t_\beta}+\chi_{m_\beta,t_\alpha}-2\delta_{\alpha\beta}\chi_{m_\gamma,t_\gamma}\Big],
\label{S-eq:Dmol}
\end{align}
where $\epsilon_{\alpha\gamma\delta}\epsilon_{\beta\delta\zeta}=\delta_{\alpha\zeta}\delta_{\gamma\beta}-\delta_{\alpha\beta}\delta_{\gamma\zeta}$ has been used for the toroidal part.
As $M_{\alpha\beta}$ is symmetric, the trace of the first two terms vanishes, and Eqs.~\eqref{eq:molG0} and \eqref{eq:molGab} follow.
At $T=0$, $\chi_{A,B}=2\sum_n^{\rm occ}\sum_m^{\rm unocc}{\rm Re}[A_{nm}B_{mn}]/(E_m-E_n)$.
The same result is obtained from the second-order perturbation with respect to $H_1$ in the Poincar\'e gauge, $\bm{A}(\bm{r})=-\frac{1}{2}\bm{r}\times\bm{B}-\frac{1}{3}\bm{r}\times(r_\alpha\partial_\alpha\bm{B})-\cdots$, compared with Eq.~\eqref{eq:OmegaB} ($e^2/c^2r_e=m_0$).

\textbf{Remarks.} (i) $\bm{m}^{\rm o}$, $M_{\alpha\beta}$, and $\bm{t}$ individually depend on the choice of the origin, while $D_{\alpha\beta}$ does not. Without the SOC, the spin contribution vanishes and only the orbital part remains.
(ii) The rotatory strength of the natural optical activity, ${\rm Im}[\braket{0|\bm{r}|e}\cdot\braket{e|\bm{m}|0}]$~\cite{Rosenfeld1929}, involves the electric dipole and vanishes in the static limit by the sum rule~\cite{Condon1937}, which is the molecular counterpart of $g_0=0$.

\subsection{Correspondence to the crystal}

In the Green-function representation, the same correspondence appears as ``$\bm{k}$ derivative $\leftrightarrow$ commutator with the position''.
In a finite system, $\bm{v}=(i/\hbar)[H,\bm{r}]$ leads to $\mathcal{G}v^a\mathcal{G}=(i/\hbar)[\mathcal{G},r_a]$, and $\partial_a\mathcal{G}=\hbar \mathcal{G}v^a\mathcal{G}$ in Eq.~\eqref{S-eq:dG} is its crystalline counterpart.
For example, one velocity in Eq.~\eqref{S-eq:Dss} is replaced by the position $r_\beta$, giving $D^{\rm ss}_{\alpha\beta}=-(n_{\rm m}m_0/4)[\epsilon_{\alpha\gamma\delta}\chi_{m^{\rm s}_\gamma,r_\beta m^{\rm s}_\delta}+\epsilon_{\beta\gamma\delta}\chi_{m^{\rm s}_\gamma,r_\alpha m^{\rm s}_\delta}]$, which is the spin part of Eq.~\eqref{S-eq:Dmol}.

In crystals, the matrix elements of the total velocity can also be divided into the ``time derivative of the polarization'' and the ``magnetic remainder'', and for the same reason as in Step 3, $D_{\alpha\beta}=D^{\rm M}_{\alpha\beta}+D^{\rm c}_{\alpha\beta}$ holds exactly, where $D^{\rm M}$ is the correlation between the magnetic multipoles and $D^{\rm c}$ is the contact term arising from the equal-time commutator.
The position operator is, however, not available as it stands, and its role is played by the operator constructed from the interband Berry connection, $\mathcal{A}^a_{nm}=-i\hbar v^a_{nm}/(\epsilon_n-\epsilon_m)$.
Since its components do not commute with each other, as related to the Berry curvature and the quantum metric, the contact term that vanishes in molecules remains.
$D_{\alpha\beta}$ of a crystal is thus understood as the sum of the magnetic-multipole correlations of the same form as in the molecular limit and the contact term of quantum-geometric origin.

\section{Tight-binding formulation and details of the square-tube model}\label{S-sec:tb}

\subsection{Formulas}

\textbf{Bloch matrix.} Let $\ket{\bm{R}i}$ be the orbital at the position $\bm{r}_i$ in the unit cell $\bm{R}$ (the index $i$ includes the spin, if any), and take the basis including the orbital positions in the phase, $\ket{i\bm{k}}=\frac{1}{\sqrt{N_c}}\sum_{\bm{R}}e^{i\bm{k}\cdot(\bm{R}+\bm{r}_i)}\ket{\bm{R}i}$.
The Bloch matrix is
\begin{align}
  h_{ij}(\bm{k})=\sum_{\bm{d}}t_{ij}(\bm{d})e^{i\bm{k}\cdot\bm{d}},\qquad
  h(\bm{k})\ket{n\bm{k}}=\epsilon_{n\bm{k}}\ket{n\bm{k}},
  \label{S-eq:tbh}
\end{align}
where $t_{ij}(\bm{d})=\braket{\bm{0}i|H|\bm{R}j}$ is the hopping integral from the orbital $j$ to $i$ with the bond vector $\bm{d}=\bm{R}+\bm{r}_j-\bm{r}_i$ ($\bm{d}=\bm{0}$ represents the orbital energy and the on-site SOC).

\textbf{Total velocity.} The vector potential is introduced through the Peierls phase along the bond as $t_{ij}(\bm{d})\to t_{ij}(\bm{d})\exp[\frac{ie}{\hbar c}\int_{\bm{r}_i}^{\bm{r}_i+\bm{d}}\bm{A}\cdot d\bm{l}]$.
From the term linear in $\bm{A}$, the matrix corresponding to the total velocity is
\begin{align}
\big[\bm{w}_{\bm{k}}(\bm{q})\big]_{ij}=\frac{i}{\hbar}\sum_{\bm{d}}t_{ij}(\bm{d})\bm{d}e^{i\bm{k}\cdot\bm{d}}j_0\Big(\frac{\bm{q}\cdot\bm{d}}{2}\Big)
  +i\kappa_s\big(\bm{q}\times\bm{\sigma}\big)_{ij},\qquad j_0(x)=\frac{\sin x}{x}.
  \label{S-eq:tbw}
\end{align}
The first term reduces to $\hbar^{-1}\partial h/\partial\bm{k}$ for $\bm{q}\to\bm{0}$.
The factor $j_0$ is the average of $e^{-i\bm{q}\cdot\bm{r}}$ over the bond, with which the Ward--Takahashi identity $\hbar\bm{q}\cdot\bm{w}_{\bm{k}}(\bm{q})=h(\bm{k}_+)-h(\bm{k}_-)$ holds exactly for arbitrary $\bm{q}$.

\textbf{Indicators.} With Eqs.~\eqref{S-eq:tbh} and \eqref{S-eq:tbw}, Eq.~\eqref{eq:helicity} is evaluated as
\begin{align}
G(\bm{q})=-\frac{m_0}{4qV}\sum_{\bm{k}}\sum_{nm}\Pi_{nm}\Big[\big|\braket{n\bm{k}_-|w^+|m\bm{k}_+}\big|^2-\big|\braket{n\bm{k}_-|w^-|m\bm{k}_+}\big|^2\Big].
\label{S-eq:tbG}
\end{align}
For a fixed direction $\hat{\bm{q}}$, $G$ is computed for several small values of $q$ and fitted to $G=g_0+(D_{\alpha\beta}\hat{q}_\alpha\hat{q}_\beta)q^2+O(q^4)$; the vanishing of $g_0$ serves as a check.
The six components of $D_{\alpha\beta}$ are determined from six directions, and fewer directions suffice when the independent components are reduced by symmetry.
The following points should be noted.
(i) Equation~\eqref{S-eq:tbG} is for an infinite system (periodic boundary conditions) without edges or surfaces, and the $\bm{k}$ summation is over the whole Brillouin zone.
(ii) As $D_{\alpha\beta}$ carries the information on the spatial distribution of the magnetization current, the orbital positions $\bm{r}_i$ enter the result. They are all contained in the bond vectors $\bm{d}$, and enter through (a) the prefactor $\bm{d}$ in Eq.~\eqref{S-eq:tbw}, which is present already at $\bm{q}=\bm{0}$, (b) the phases $e^{i\bm{k}_\pm\cdot\bm{d}}$ in $h(\bm{k}\pm\bm{q}/2)$ determining $\ket{n\bm{k}_\pm}$ [in a basis without $\bm{r}_i$ in the phase, the factors $e^{\mp i\bm{q}\cdot\bm{r}_i/2}$ must be supplemented in the matrix elements], and (c) the factor $j_0$. The structural information is reflected in $D_{\alpha\beta}$ mainly through (a) and (b).
(iii) The $q^2$ term of $j_0(x)=1-x^2/6+\cdots$ contributes at the same order as $D_{\alpha\beta}$, and $j_0$ must not be approximated by unity.
(iv) The diamagnetic term arising from the second order of the Peierls phase is symmetric in $(\alpha,\beta)$ and does not contribute to $G(\bm{q})$. The factor $m_0$ in Eq.~\eqref{S-eq:tbG} results from factoring out $r_e$ and is unrelated to the effective mass of the model.
(v) The hopping phases change under the redefinition of the orbital phases, $c_i\to e^{i\theta_i}c_i$, and the physically meaningful part of the Peierls phases is the sum along a closed loop $C$ of hoppings, $\frac{e}{\hbar c}\oint_C\bm{A}\cdot d\bm{l}=2\pi\Phi_C/\phi_0$ with the flux $\Phi_C$ through the loop and $\phi_0=hc/e$. The thermodynamic potential depends on $\bm{A}$ only through $\Phi_C$. In a model without closed loops (such as a single helical chain with a nearest-neighbor hopping only), the orbital part of $D_{\alpha\beta}$ vanishes, which can be shown by an appropriate gauge transformation.
(vi) Intraorbital currents, i.e., the matrix elements corresponding to the atomic orbital magnetic moment, are not included in Eq.~\eqref{S-eq:tbw}; if necessary, the on-site orbital angular momentum is added in the same form as the spin part, $i\bm{q}\times\bm{m}^{\rm o}$.

\subsection{Bloch representation for tight-binding models}

$D_{\alpha\beta}$ is obtained directly by the expansion in $\bm{q}$, as in the continuum model.
We treat the orbital part [the first term of Eq.~\eqref{S-eq:tbw}].
Since $h(\bm{k})$ is a general function of $\bm{k}$ (not quadratic in $\bm{k}$), two points differ from the continuum model.
With the directional derivative $\mathcal{D}\equiv\hat{\bm{q}}\cdot\partial_{\bm{k}}$, we write
\begin{align}
h_\alpha\equiv\partial_\alpha h,\qquad h^{(n)}\equiv\mathcal{D}^nh,\qquad h^{(2)}_\alpha\equiv\partial_\alpha\mathcal{D}^2h,
\end{align}
which are given analytically by the bond sums, e.g., $h_\alpha=\sum_{\bm{d}}(id_\alpha)t(\bm{d})e^{i\bm{k}\cdot\bm{d}}$ and $h^{(n)}=\sum_{\bm{d}}(i\hat{\bm{q}}\cdot\bm{d})^nt(\bm{d})e^{i\bm{k}\cdot\bm{d}}$.

(a) In Eq.~\eqref{S-eq:dG}, $\hbar^2\delta_{ab}/m_0$ is replaced by $\partial_a\partial_bh$, and a term with the third derivative is added: for $\mathcal{G}=(z-h)^{-1}$,
\begin{align}
&
\mathcal{D}\mathcal{G}=\mathcal{G}h^{(1)}\mathcal{G},
\qquad
\mathcal{D}^2\mathcal{G}=2\mathcal{G}h^{(1)}\mathcal{G}h^{(1)}\mathcal{G}+\mathcal{G}h^{(2)}\mathcal{G},
\notag\\&
\mathcal{D}^3\mathcal{G}=6\mathcal{G}(h^{(1)}\mathcal{G})^3+3\big[\mathcal{G}h^{(2)}\mathcal{G}h^{(1)}\mathcal{G}+\mathcal{G}h^{(1)}\mathcal{G}h^{(2)}\mathcal{G}\big]+\mathcal{G}h^{(3)}\mathcal{G}.
\end{align}

(b) The total velocity itself has a correction of the order of $q^2$ owing to the factor $j_0$. From $j_0(x)=1-x^2/6+\cdots$ and $(\bm{q}\cdot\bm{d})^2e^{i\bm{k}\cdot\bm{d}}=-(\bm{q}\cdot\partial_{\bm{k}})^2e^{i\bm{k}\cdot\bm{d}}$,
\begin{align}
\bm{w}_{\bm{k}}(\bm{q})=\Big[1+\frac{q^2}{24}\mathcal{D}^2+O(q^4)\Big]\bm{v}_{\bm{k}},\qquad \bm{v}_{\bm{k}}=\frac{1}{\hbar}\frac{\partial h}{\partial\bm{k}}.
\end{align}

Extracting the coefficient of $q^3$ in $P_{\alpha\beta}(\bm{q})$, we obtain the directional function $F(\hat{\bm{q}})=D_{\alpha\beta}\hat{q}_\alpha\hat{q}_\beta$ in terms of the band correlator, Eq.~\eqref{S-eq:corr} (the matrix elements are taken between the eigenstates of $h(\bm{k})$),
\begin{align}
&
F(\hat{\bm{q}})=\epsilon_{\alpha\beta\gamma}\frac{m_0}{96\hbar^2i}\hat{q}_\gamma\Big\{
6\cor{h_\alpha,h^{(1)},h^{(1)},h^{(1)},h_\beta}
-6\cor{h_\alpha,h^{(1)},h^{(1)},h_\beta,h^{(1)}}
\notag\\&\hspace{2cm}
+3\cor{h_\alpha,h^{(2)},h^{(1)},h_\beta}
+3\cor{h_\alpha,h^{(1)},h^{(2)},h_\beta}
-3\cor{h_\alpha,h^{(2)},h_\beta,h^{(1)}}
\notag\\&\hspace{3cm}
+\cor{h_\alpha,h^{(3)},h_\beta}
+\cor{h^{(2)}_\alpha,h^{(1)},h_\beta}
-\cor{h^{(2)}_\alpha,h_\beta,h^{(1)}}\Big\}.
\label{S-eq:tbFB}
\end{align}
(i) The first five terms are the directional form of Eq.~\eqref{eq:Doo} with $\hbar v^a\to\partial_ah$ and $\hbar^2\delta_{ab}/m_0\to\partial_a\partial_bh$, and the last three terms contain the third derivatives of $h(\bm{k})$; the last two of them arise from the factor $j_0$.
In the continuum limit, $h^{(2)}\to\hbar^2/m_0$, $h^{(3)}\to0$, and $h^{(2)}_\alpha\to0$, Eq.~\eqref{S-eq:tbFB} reduces to Eq.~\eqref{eq:Doo}.
(ii) Equation~\eqref{S-eq:tbFB} contains only the $\bm{k}$ derivatives of the Bloch matrix in zero field, Eq.~\eqref{S-eq:tbh}; the orbital positions enter through the bond vectors $\bm{d}$ in its phase factors.
(iii) $D_{\alpha\beta}$ is determined by evaluating $F(\hat{\bm{q}})$ in six directions or fewer; no fitting with respect to $q$ is necessary, while band sums up to fivefold and the divided differences treating the degeneracy properly, Eq.~\eqref{S-eq:dd}, are required.
(iv) Equation~\eqref{S-eq:tbFB} agrees with the coefficient of $q^2$ of Eq.~\eqref{S-eq:tbG} within the numerical accuracy (see below); without the last two terms, it agrees with Eq.~\eqref{S-eq:tbG} with $j_0\to1$, which deviates from the correct value.
The direct evaluation of Eq.~\eqref{S-eq:tbG} at sufficiently small $q\hat{\bm{q}}$ points is convenient for practical purposes.

\subsection{Square-tube model}

We give the details of the model defined by Eqs.~\eqref{eq:site} and \eqref{eq:H0}.

\textbf{Boundary conditions.} The tube is infinitely long along $z$ (periodic boundary conditions) and is treated by the $k_z$ summation.
In the $xy$ plane, identical tubes are arranged with the density of one tube per cross-sectional area $S$ without intertube hopping.
Each tube is an isolated system of a finite extent $\rho$ in the plane, and $G(\bm{q})$ can be finite also for in-plane $\bm{q}$.
$G(\bm{q})$ of the array is that of a single tube multiplied by the areal density $1/S$, and $V^{-1}\sum_{\bm{k}}=S^{-1}\int_{-\pi/a}^{\pi/a}dk_z/2\pi$.

\textbf{Symmetry.} The atomic positions, Eq.~\eqref{eq:site}, have mirror planes and are achiral.
For $h_G=0$, the Hamiltonian has the same symmetry, and the point group is $4/mmm$.
The mirror operations interchange $t_R$ and $t_L$, while the fourfold rotation about the tube axis and the twofold rotations about the axes perpendicular to it leave them unchanged.
Hence $h_G=t_R-t_L$ plays the role of a chirality-inducing field, and the point group for $h_G\neq0$ is $422$, where the independent components are $D_{xx}=D_{yy}$ and $D_{zz}$, i.e., $G_0=(2D_{xx}+D_{zz})/3$ and $G_u=(D_{zz}-D_{xx})/\sqrt{3}$.
In this model, the atomic positions carry no information on chirality, which resides solely in the chirality-inducing field $h_G$ in $H$.

\textbf{Bands.} The bands are classified by the crystal angular momentum (CAM) $j=0,\pm1,2$ about the tube axis (the phase $e^{i\pi jl/2}$ with respect to the leg index $l$),
\begin{align}
  \epsilon_j(k)=-2t_z\cos ka-2t_p\cos\frac{\pi j}{2}-2t_R\cos\Big(ka+\frac{\pi j}{2}\Big)-2t_L\cos\Big(ka-\frac{\pi j}{2}\Big).
\end{align}
For $j=\pm1$, $\epsilon_{\pm1}(k)=-2t_z\cos ka\pm2h_G\sin ka$, i.e., the chirality-inducing field locks the CAM $j$ to the wave number $k$, with $\epsilon_{+1}(k)=\epsilon_{-1}(-k)$, while $\epsilon_0(k)$ and $\epsilon_2(k)$ are even in $k$.
The spectrum is invariant under $h_G\to-h_G$, and the handedness appears in the correspondence between the CAM and the direction of propagation.
For $t_z/t_p=0.2$ and $h_G/t_p=0.1$, the bands lie in $[-2.6,-1.4]$ ($j=0$), $[-0.45,0.45]$ ($j=\pm1$), and $[1.8,2.2]$ ($j=2$) in units of $t_p$, with gaps at $1/4$ and $3/4$ fillings.
The lower gap closes at $|h_G|/t_p\simeq0.37$, and Fig.~\ref{fig:tb}(b) is shown for $|h_G|/t_p\leq0.25$.

\begin{figure}[t]
\includegraphics[width=13cm]{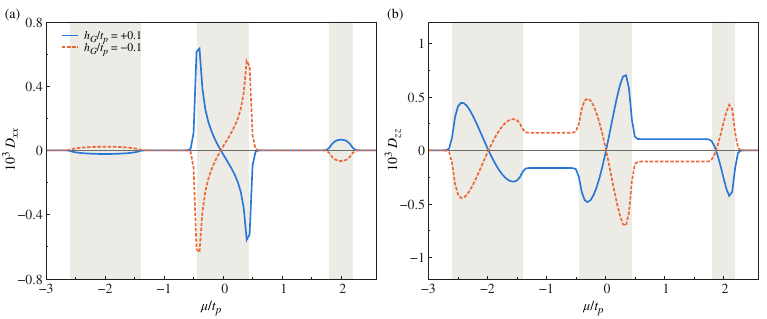}
\caption{Chemical-potential dependence of (a) $D_{xx}=D_{yy}$ and (b) $D_{zz}$ of the square-tube model in units of $D_0$ for $h_G/t_p=+0.1$ (solid) and $-0.1$ (dashed). The shaded regions represent the bands.}
\label{S-fig:mu}
\end{figure}

\textbf{Numerical details.} The results are obtained from Eq.~\eqref{S-eq:tbFB} for $\hat{\bm{q}}\parallel\bm{e}_x$ and $\bm{e}_z$ with 400 points of $k_z$ ($D_{yy}=D_{xx}$ by the fourfold axis).
They agree with the coefficient of $q^2$ extracted from Eq.~\eqref{S-eq:tbG} at $qa=0.04$, $0.08$, and $0.12$: for all the data shown in Fig.~\ref{fig:tb} and Fig.~\ref{S-fig:mu}, the difference is at most $1.4\times10^{-8}D_0$, i.e., $10^{-5}$ of the largest value.
$D_{\alpha\beta}$ is measured in units of $D_0=m_0t_pa^4/\hbar^2S$; e.g., $D_0\simeq3.3$ for $t_p=1$~eV, $a=5$~\AA, and $S=a^2$.
$g_0$ and $D_{xy}$ vanish within the numerical accuracy.

\textbf{Results.} The chemical-potential dependence of the components $D_{xx}$ and $D_{zz}$ is shown in Fig.~\ref{S-fig:mu}.
(i) For $h_G=0$, all the components of $D_{\alpha\beta}$ vanish within the numerical accuracy ($\sim10^{-15}$), with the same atomic positions and the other hoppings.
(ii) All the components are odd in $h_G$. In the insulating state at $1/4$ filling ($\mu/t_p=-0.85$), $G_0\simeq-6\times10^{-4}h_G/t_p$ for small $h_G$; it becomes nonlinear for larger $|h_G|$ and changes sign at $|h_G|/t_p\simeq0.2$. In the metallic state at $\mu=0$, $G_0$ is approximately proportional to $h_G|h_G|$ for small $|h_G|$.
(iii) In the two gaps, the indicators are constant: for $h_G/t_p=0.1$, $G_0=-5.5\times10^{-5}$ in the lower gap and $3.5\times10^{-5}$ in the upper gap. There, $D_{xx}=D_{yy}$ vanishes except for exponentially small thermally activated values, and only $D_{zz}$ is finite, so that $G_0=D_{zz}/3$ and $G_u=D_{zz}/\sqrt{3}$ [Fig.~\ref{S-fig:mu}(a)]. This is because, for $\bm{q}$ perpendicular to the tube, the interband matrix elements of the in-plane component of the total velocity are those of the time derivative of a layer-diagonal operator, which cancel the energy denominators, while the Bloch states of each band are independent of $k$ and their Wannier functions are confined to a single layer; the remaining equal-time correlation with the current along the tube then vanishes.
(iv) When the chemical potential lies in a band, the Fermi-surface contribution is added, and the indicators depend strongly on the chemical potential and even change sign. When all the bands are empty or occupied, $D_{\alpha\beta}$ trivially vanishes.
(v) Representative values for $h_G/t_p=0.1$ are $D_{xx}\simeq0$ and $D_{zz}=-1.65\times10^{-4}$ in the insulating state ($\mu/t_p=-0.85$), and $D_{xx}=-2.4\times10^{-5}$ and $D_{zz}=-3.0\times10^{-5}$ in the metallic state ($\mu=0$).

\end{document}